\documentclass[a4paper,12pt]{article}
\pdfoutput=1

\usepackage{jcappub} 

\usepackage{subfigure}
\usepackage{dcolumn}
\usepackage{array} 
\usepackage{longtable}
\usepackage{booktabs} 
\usepackage[T1]{fontenc} 
\usepackage{hyperref}
\usepackage{multirow}
\usepackage{caption}
\usepackage{placeins}
\usepackage{longtable}

\def\doi{http://doi.org}

\def\d{\mathrm{d}}

\usepackage{xcolor}

\usepackage{orcidlink}

\title{Total neutrino mass bounds and evidence for dynamical dark energy: dependence on parametrization and supernova sample}

\author[a]{Sonej Alam\orcidlink{0009-0008-8322-2923}}
\author[a]{Md.~Wali Hossain\orcidlink{0000-0001-6969-8716}}

\affiliation[a]{Department of Physics, Jamia Millia Islamia,\\ New Delhi 110025, India}

\emailAdd{sonejalam36@gmail.com}
\emailAdd{mhossain@jmi.ac.in}

\abstract{
We investigate how cosmological constraints on the total neutrino mass, $\sum m_\nu$, depend on the parametrization of dynamical dark energy. Alongside $\Lambda$CDM, we consider three two-parameter equation of state parametrizations: Chevallier-Polarski-Linder (CPL), Power-Law (PL), and Modified Power-Law (MPL), comparing the more flexible PL and MPL forms with CPL at fixed parameter dimensionality. CPL and MPL asymptote to a constant equation of state at high redshift, whereas PL evolves monotonically unless its evolution is frozen at early times. We constrain the models using Planck 2018 CMB, DESI DR2 BAO, and three Type Ia supernova compilations: Pantheon+, DESY5, and Union3. For Pantheon+, the $95\%$ CL upper limits on $\sum m_\nu$ are $0.061$, $0.090$, $0.071$, and $0.095$ eV for $\Lambda$CDM, CPL, PL, and MPL, respectively, with PL giving the tightest bound among the dynamical models. For DESY5 and Union3, CPL allows the largest neutrino mass, while PL again yields the tightest bound. These results demonstrate the sensitivity of neutrino mass constraints to the assumed dark energy parametrization. All three dynamical models improve the minimum $\chi^2$ relative to $\Lambda$CDM, but the Bayesian evidence does not consistently favour them. For Pantheon+, $\Delta\ln\mathcal{Z}=-2.75$, $-2.66$, and $-2.80$ for CPL, PL, and MPL, respectively, favouring $\Lambda$CDM. For DESY5, the values ($0.57$, $0.40$, and $0.38$) indicate inconclusive evidence, with a very small numerical preference for dynamical dark energy. For Union3, the values ($-0.544$, $-1.694$, and $-0.684$) favour $\Lambda$CDM, with inconclusive evidence for CPL and MPL and weak evidence for PL. These results demonstrate that neutrino mass constraints depend on the assumed dark energy parametrization and that improved bestfit $\chi^2$ values do not necessarily translate into Bayesian evidence favouring dynamical dark energy.
}


\begin{document}
\maketitle
\flushbottom 

\section{Introduction}

The concordance $\Lambda$ cold dark matter ($\Lambda$CDM) model, with a cosmological constant $\Lambda$ and cold dark matter, is the standard framework for the evolution of the Universe. It fits a broad range of data, including the cosmic microwave background (CMB), baryon acoustic oscillations (BAO), Type Ia supernovae (SNe Ia), and large-scale structure, and describes both the expansion history and structure formation well. Despite this success, $\Lambda$CDM faces open problems. On the theoretical side, the cosmological constant problem is one of the most persistent puzzles in physics. Observationally, the model faces the $>5\sigma$ tension between the local $H_0$ from SH0ES \cite{Riess:2021jrx} and the value inferred from Planck CMB data under $\Lambda$CDM \cite{Planck:2018vyg}, and the $S_8=\sigma_8\sqrt{\Omega_{\rm m0}/0.3}$ tension between early- and late-time measurements of matter clustering \cite{Perivolaropoulos:2021jda,Kilo-DegreeSurvey:2023gfr}. These tensions could reflect unaccounted systematics, or they could point to physics beyond $\Lambda$CDM \cite{Kamionkowski:2022pkx,Freedman:2023jcz,Bernal:2016gxb,Knox:2019rjx}. More recently, the Dark Energy Spectroscopic Instrument (DESI) has reported evidence for a departure from a cosmological constant. Using the CPL parametrization of the dark energy equation of state \cite{Chevallier:2000qy,Linder:2002et}, DESI DR1 found a $2.6\sigma$ preference for dynamical dark energy over $\Lambda$CDM \cite{DESI:2024mwx}, rising to about $3.1\sigma$ with DR2 \cite{DESI:2025zgx,DESI:2025wyn}. Combined with Type Ia supernova data, the significance reaches $2.8\sigma$--$4.2\sigma$ depending on the supernova compilation \cite{DESI:2025zgx,DESI:2024aqx,DESI:2024kob,DESI:2025wyn}. This has renewed interest in phenomenological and theoretical models of dynamical dark energy \cite{Gomez-Valent:2021cbe,Gomez-Valent:2022bku,Giare:2024smz,Berghaus:2024kra,Wolf:2025jlc,Lee:2025pzo,Zhong:2025gyn,Yao:2025wlx,Qu:2024lpx,Wang:2024dka,Giare:2024gpk,Gialamas:2024lyw,Shlivko:2024llw,Ye:2024ywg,Bhattacharya:2024hep,Ramadan:2024kmn,Jiang:2024xnu,Payeur:2024dnq,Malekjani:2024bgi,Wolf:2023uno,Wolf:2024eph,Wolf:2024stt,Park:2024vrw,Dinda:2024kjf,Dinda:2024ktd,Jiang:2024viw,Colgain:2024xqj,Bhattacharya:2024kxp,Akthar:2024tua,Chan-GyungPark:2025cri,Ferrari:2025egk,Peng:2025nez,Colgain:2024mtg,Mukherjee:2024ryz,Mukherjee:2025myk,Mukherjee:2025ytj,Berbig:2024aee,Li:2024qso,Li:2024qus,Li:2025owk,Borghetto:2025jrk,Carloni:2024zpl,Liu:2025mub,Wolf:2025jed,Chudaykin:2024gol,Sohail:2024oki,Hossain:2025grx,Cheng:2025lod,Scherer:2025esj,Pedrotti:2025ccw,Escamilla:2023oce,Liu:2025myr,Lu:2025gki,Wolf:2025acj,Cline:2025sbt,Wang:2025dtk,VanRaamsdonk:2025wvj,Peng:2025tqt,Yang:2025oax,Jiang:2025hco,Ishak:2025cay,Shlivko:2025fgv,Silva:2025twg,Gialamas:2025pwv,Cortes:2025joz,Artola:2025zzb,Dinda:2025hiu,Park:2025fbl,Blanco:2025vva,Li:2025muv,Zhang:2025dwu,Alam:2025epg,Hossain:2025gpr,Nojiri:2025low, Alam:2026wqu,Nojiri:2025uew,2025IJMPD..3450058P,Adil:2026ift,Tasinato:2026qnj,DESI:2025fii}.

The absolute neutrino mass scale is a separate open question in particle physics and cosmology. Oscillation experiments show that at least two neutrino species have non-zero mass \cite{PhysRevLett.81.1562,SNO:2002ziz}, but they measure only mass squared differences and cannot fix the absolute scale or the total mass $\sum m_\nu$ \cite{LesgourguesPastor2012}. Cosmology gives an independent handle on $\sum m_\nu$ because massive neutrinos affect both the expansion of the Universe and the growth of structure \cite{HuEisenstein1998,Lesgourgues:2006nd}. Neutrinos decouple from the plasma at MeV temperatures and then free stream as the Universe expands \cite{Dolgov:2002wy}. They are relativistic early on and turn non-relativistic later, adding to the matter density and changing the expansion history. Their large thermal velocities also suppress the growth of matter fluctuations below the free-streaming scale, an effect visible in the CMB, BAO, weak lensing, galaxy clustering, and SNe Ia data \cite{HuEisenstein1998,Lesgourgues:2006nd,Lattanzi:2017ubx}. These observations give the current bounds on $\sum m_\nu$ and let us study how it correlates with the other cosmological parameters.

The bound on $\sum m_\nu$ depends on the assumed dark energy model. Massive neutrinos suppress structure growth and modify the late time expansion history, and part of these effects can be compensated by changes in the dark energy equation of state, leading to different neutrino mass constraints for different cosmological models \cite{dePutterLinder2008,Hannestad2005,Ichikawa2005,Vagnozzi2018}. In $\Lambda$CDM, where the equation of state is fixed at $w=-1$, the expansion history is tightly constrained, generally resulting in stringent upper bounds on $\sum m_\nu$. Allowing a constant but free equation of state parameter, as in $w$CDM, introduces additional freedom and can weaken these constraints \cite{Zhao:2016ecj,Zhang:2020mox,RoyChoudhury:2019hls,RoyChoudhury:2018gay}. Extending the equation of state to a time dependent form, such as the two parameter CPL parametrization \cite{Chevallier:2000qy,Linder:2002et}, provides further flexibility and can lead to weaker neutrino mass bounds compared with $\Lambda$CDM and $w$CDM. However, CPL is based on a first order Taylor expansion around the present epoch, $a=1$, and may not capture more general dark energy evolution, particularly when extrapolated beyond the low redshift regime. Recent investigations have further highlighted the interplay between neutrino masses, dark energy dynamics, and the growth of cosmic structures. Jiang et al. \cite{Jiang:2024viw} examined cosmological neutrino mass constraints in light of DESI observations, while Giarè et al. \cite{Giare:2025ath} investigated whether the apparent neutrino mass tension could be alleviated through modifications to the growth rate of matter perturbations. Wang et al. \cite{Wang:2025ker} explored the scale and redshift dependence of cosmological neutrino constraints. More recently, Ghedini et al. \cite{Ghedini:2025epp} jointly reconstructed the dark energy equation of state and the sum of neutrino masses using a model independent approach, while Barua and Desai \cite{Barua:2025adv} investigated neutrino mass constraints using an extended second order CPL parametrization. Several other studies have investigated cosmological neutrino mass constraints in extended dark energy scenarios, considering different parametrizations of the dark energy equation of state, including logarithmic, oscillating, and evolving forms, as well as holographic and other dynamical dark energy models \cite{Feng:2026pzs, Elbers:2024sha, Nair:2025uyn,Rodrigues:2025hso,RoyChoudhury:2024wri,Giare:2026oti,Yang:2026qon,Wang:2024hen,Chebat:2025kes}.

In this paper, we investigate how different descriptions of dark energy influence cosmological constraints on the sum of neutrino masses. Alongside the standard CPL parametrization, we consider two recently proposed and more flexible parametrizations, namely the power-law (PL) and modified power-law (MPL) parametrizations \cite{Hossain:2025gpr}, which allow different functional forms for the evolution of the dark energy equation of state. Although PL and MPL have different functional dependences on the scale factor, they contain the same number of free parameters as CPL. By performing a comparative analysis of CPL, PL, and MPL, we examine how the flexibility and functional forms of these parametrizations affect the degeneracy between dark energy and neutrino masses and, consequently, the inferred constraints on $\sum m_\nu$. In particular, we investigate whether these alternative and more flexible descriptions of dark energy lead to substantially different neutrino mass bounds.

We therefore compare cosmological constraints on $\sum m_\nu$ across four models. These are $\Lambda$CDM and the CPL, PL, and MPL dynamical dark energy parametrizations. In each case $\sum m_\nu$ is a free parameter, constrained by a common combination of Planck 2018 CMB temperature, polarization, and lensing data \cite{Planck:2018vyg}, DESI DR2 BAO \cite{DESI:2025zgx}, and three Type Ia supernova compilations, Pantheon+ \cite{Scolnic:2021amr}, Union3 \cite{Rubin:2023ovl}, and DESY5 \cite{DES:2024tys}. The goal is to quantify how much the inferred neutrino mass bound depends on the assumed dark energy model, and whether the PL and MPL parametrizations \cite{Hossain:2025gpr} give any statistical advantage over $\Lambda$CDM and CPL. We compare the models through the minimum $\chi^2$ and the Bayesian evidence, computed with the nested sampling code PolyChord~\cite{Handley:2015fda}. The minimum $\chi^2$ measures the quality of the best fit, while the evidence weighs the fit against the effective parameter volume of each model. Together these give a systematic check of how robust current neutrino mass bounds are once dark energy is allowed to evolve.

The paper is organized as follows. Section~\ref{sec:model_dde} introduces the dark energy parametrizations. Section~\ref{sec:data} describes the data and the Bayesian methodology. Section~\ref{sec:res} presents the results, first for Pantheon+ (Sec.~\ref{sec:res1}) and then for DESY5 and Union3 (Sec.~\ref{sec:res2}). Section~\ref{sec:conclusion} summarizes the main findings.

\section{Dynamical Dark Energy Models}
\label{sec:model_dde}

The CPL parametrization is given by
\begin{equation}
w(a) = w_0 + w_a (1-a) ,
\end{equation}
where $a$ denotes the scale factor, $w_0=w(a=1)$ and $w_{\rm a}=-(\d w(a)/\d a)|_{a=1}$.

To investigate possible deviations from a constant equation of state and from the CPL parametrization in a simple yet flexible manner, we consider a power-law (PL) form \cite{Hossain:2025gpr},
\begin{equation}
w(a) = w_0 a^{-\alpha}
= w_0 (1+z)^{\alpha} ,
\label{eq:pl_eos}
\end{equation}

where $\alpha$ is a free parameter controlling the strength of the redshift dependence. For $\alpha>0$, the original PL equation of state formally diverges as $a\to0$. To avoid this unphysical behaviour and ensure a regular equation of state at early times, we modify its high redshift evolution while retaining the original power law dependence over the redshift range relevant to late time cosmological observations. We also consider a modified power-law (MPL) parametrization \cite{Hossain:2025gpr}, which provides an alternative description of dark energy evolution with a regular high redshift limit,

\begin{equation}
w(a) = \frac{2 w_0}{1 + a^{\alpha}} ,
\label{eq:mpl_eos}
\end{equation}
which satisfies $w(a=1)=w_0$ and stays finite as $a\to0$, with $w(a\to 0)\to2w_0$. This asymptotic behaviour does not affect current observational constraints.

\begin{figure}[t]
\centering
\includegraphics[scale=0.33]{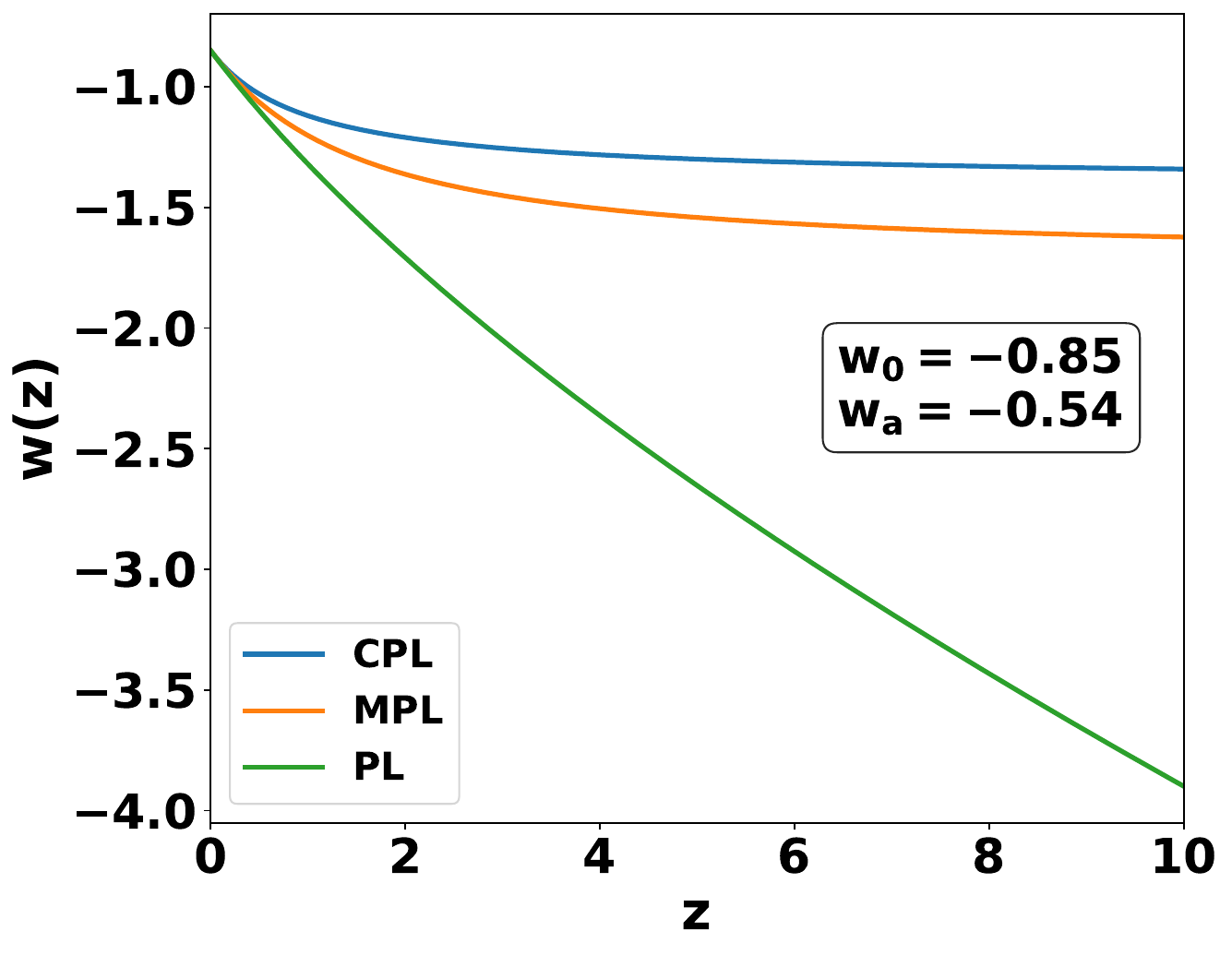}
\includegraphics[scale=0.39]{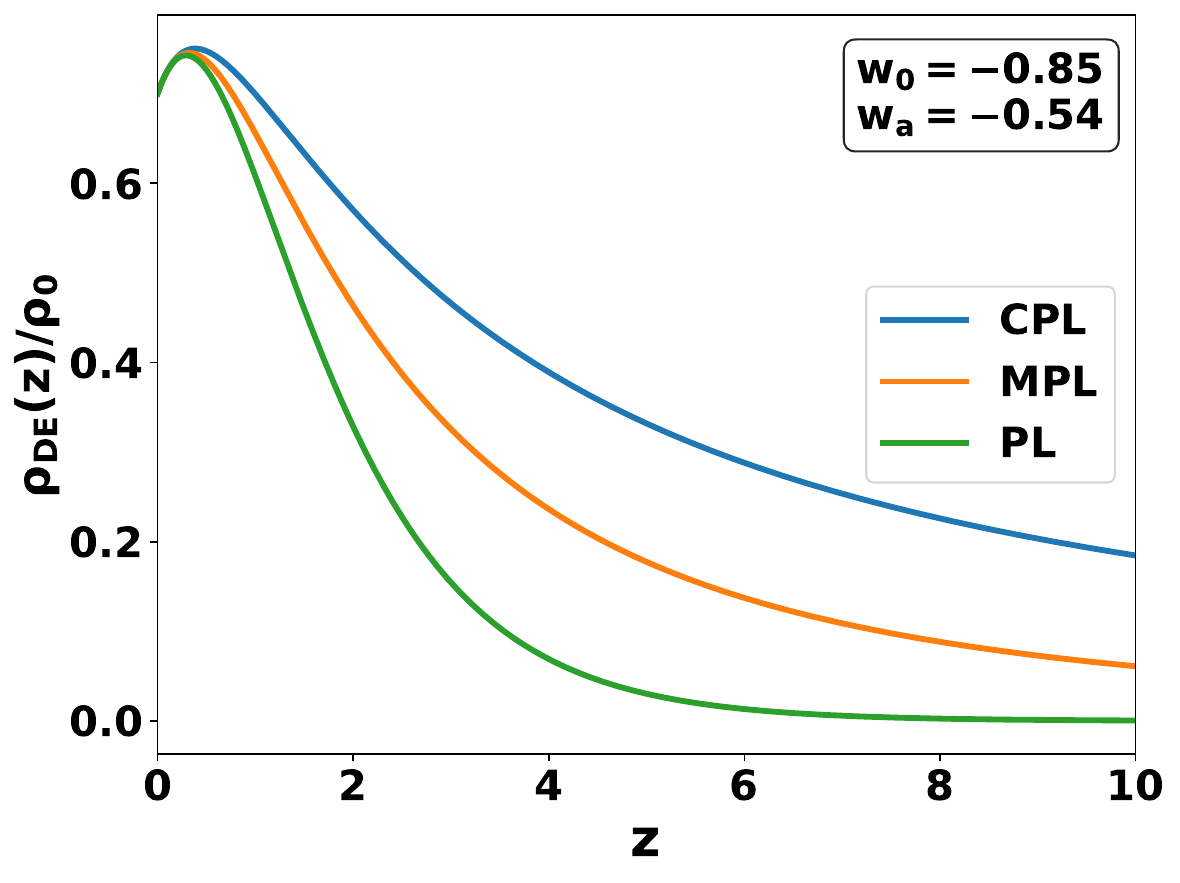}
\caption{Left: Evolution of the dark energy equation of state, $w(z)$, as a function of redshift $z$. Right: Evolution of the dark energy density, $\rho_{DE}(z)/(3H_0^2)$, as a function of redshift $z$ for the CPL, MPL, and PL parametrizations.}
\label{fig:dyn}
\end{figure}

Expanding around the present epoch ($a=1$), both parametrizations reduce to a CPL-like behavior with $w(a=1)=w_0$, and the corresponding effective slopes are
\begin{align}
w_{{\rm a},_{\rm PL}} &= -\left.\frac{dw}{da}\right|_{a=1} = \alpha w_0 , \\
w_{{\rm a},_{\rm MPL}} &= -\left.\frac{dw}{da}\right|_{a=1} = \frac{\alpha w_0}{2} .
\end{align}
The evolution of the dark energy density follows from the conservation equation. For the PL case, we obtain
\begin{equation}
\rho_{\rm DE,PL}(z) = \rho_{\rm DE,0}(1+z)^3
\exp\left[\frac{3 w_0}{\alpha}
\left((1+z)^{\alpha}-1\right)\right],
\label{eq:rho_pl_new}
\end{equation}
which smoothly approaches the standard $w$CDM scaling when $\alpha \to 0$. For the MPL parametrization, the density evolves as
\begin{equation}
\rho_{\rm DE,MPL}(z) = \rho_{\rm DE,0}(1+z)^3
\left(\frac{1 + (1+z)^{\alpha}}{2}\right)^{\frac{6 w_0}{\alpha}},
\label{eq:rho_mpl_new}
\end{equation}
again recovering the $w$CDM limit as $\alpha\to0$. At sufficiently high redshift the asymptotic scaling becomes $\rho_{\rm DE}\propto(1+z)^{3+6w_0}$, consistent with $w\to2w_0$.

These different functional forms give distinguishable background evolution. Figure~\ref{fig:dyn} shows $w(z)$ and $\rho_{\rm DE}(z)$ for CPL, MPL, and PL at the same $w_0$ and $w_a$. The three curves nearly overlap at low redshift but separate increasingly for $z>0.1$, where the different functional forms drive $w(z)$ and $\rho_{\rm DE}(z)$ apart. So parametrizations that look identical at late times can predict very different dark energy evolution at higher redshift.

\begin{figure}[t]
\centering
\includegraphics[height=5.9cm, width=0.5\linewidth]{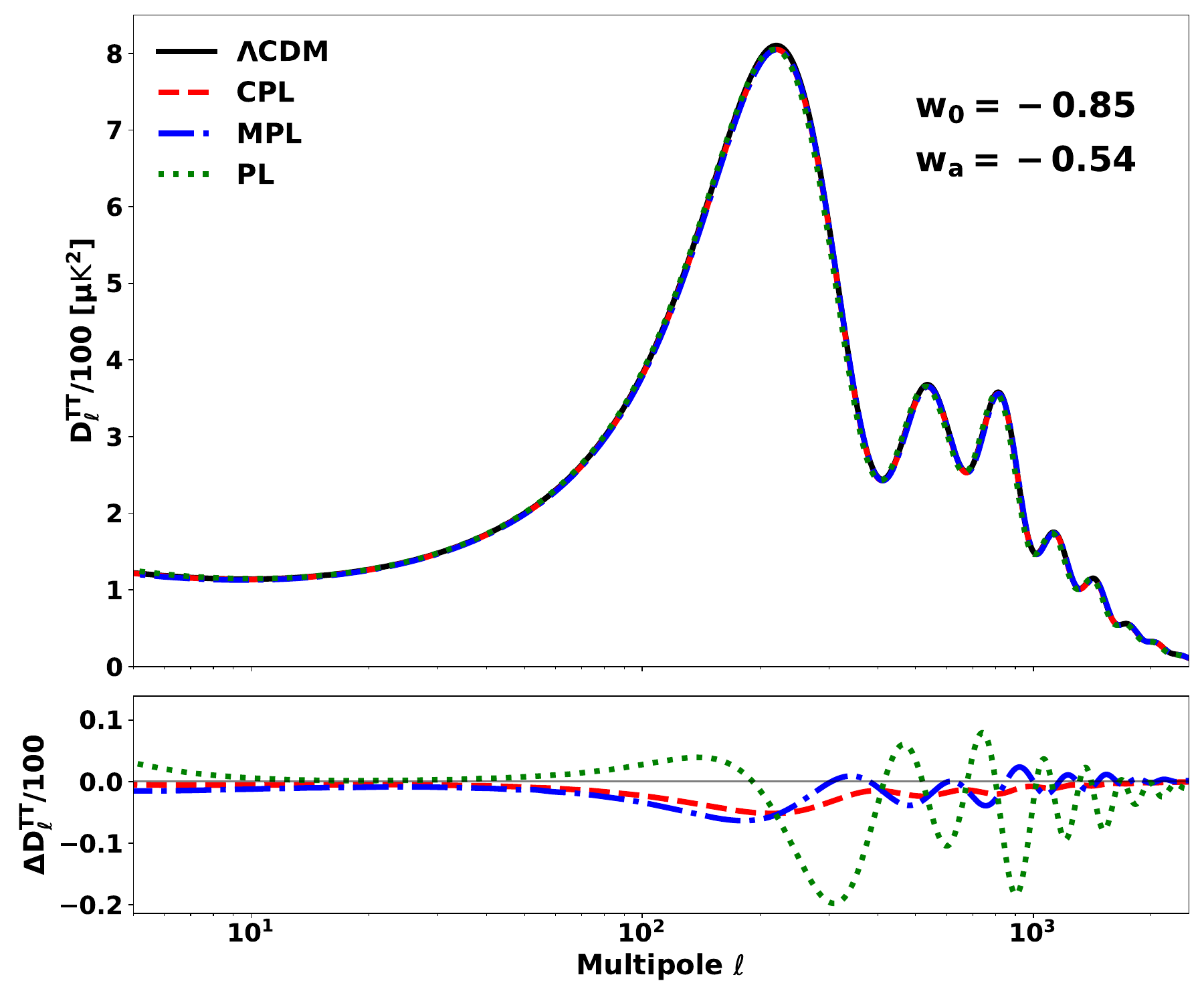}~~~~~~
\includegraphics[height=5.5cm, width=0.5\linewidth]{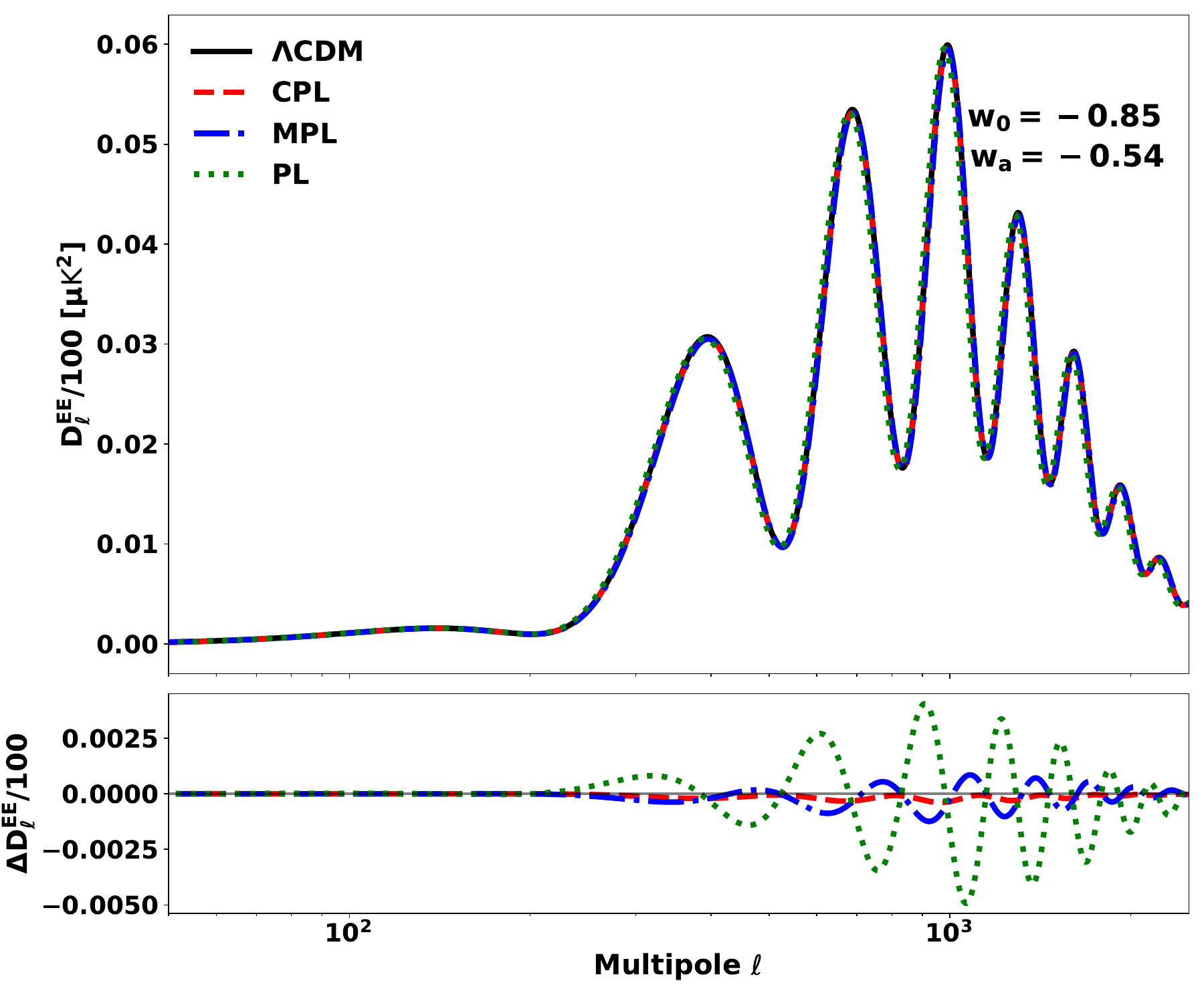}
\includegraphics[height=5.5cm, width=0.55\linewidth]{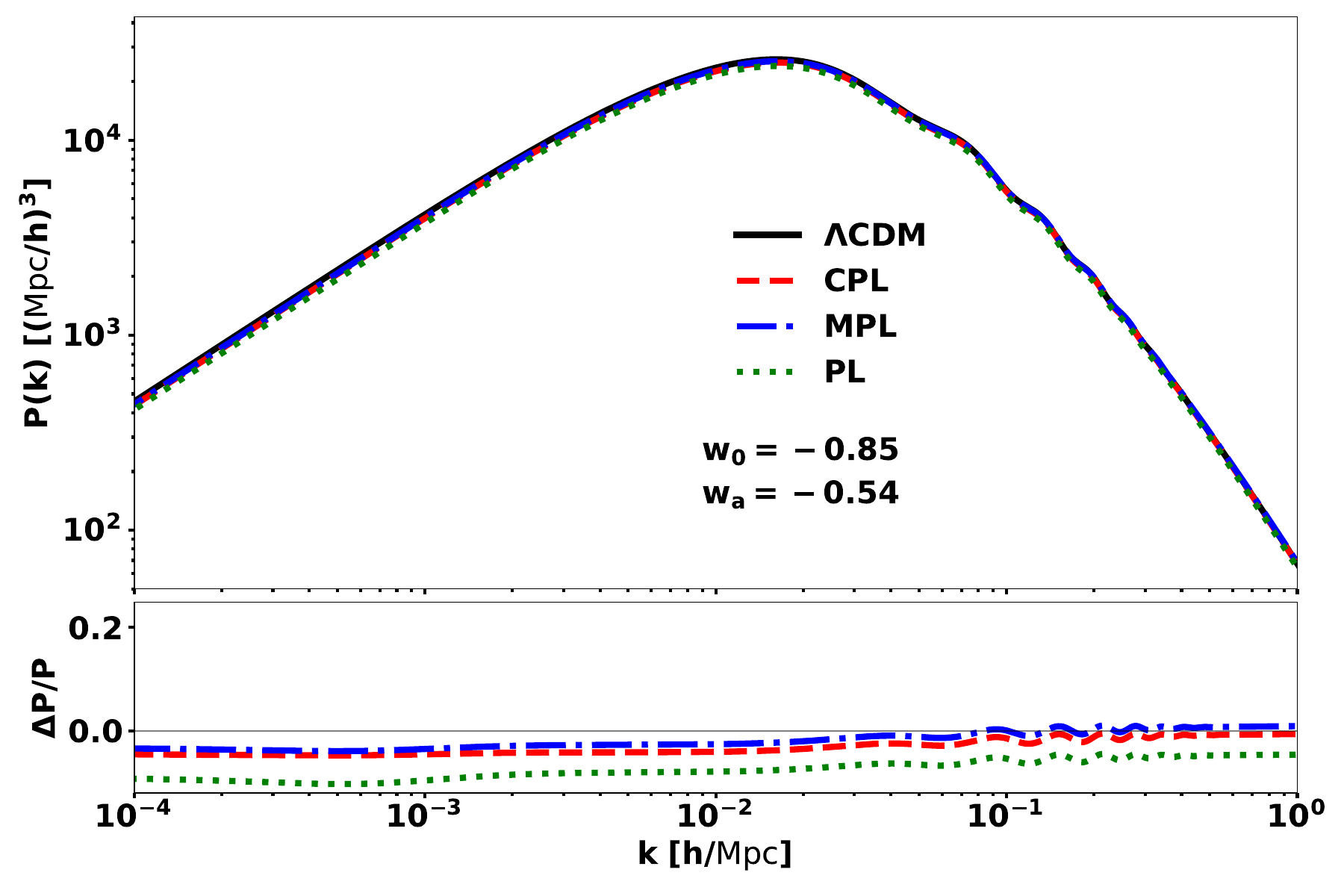}
\caption{Lensed CMB temperature (TT, top) and E-mode polarization (EE, middle) power spectra, shown as $\mathcal{D}_{\ell}^{TT}$ and $\mathcal{D}_{\ell}^{EE}$, respectively, together with their residuals relative to the $\Lambda$CDM prediction. Bottom: matter power spectrum $P(k)$ and its corresponding residual relative to the $\Lambda$CDM baseline.}
\label{fig:ps}
\end{figure}

Figure~\ref{fig:ps} shows the effect of the three parametrizations on the CMB temperature and polarization spectra and on the matter power spectrum, for $w_0=-0.85$ and $w_a=-0.54$, values allowed by current CPL constraints. Residuals relative to $\Lambda$CDM are shown in the lower panels. At these effective $w_0$ and $w_a$, the CMB spectra look similar across models, while the matter power spectrum shows larger differences.

The PL parametrization is problematic at high redshift. For these parameter values, its equation of state grows increasingly negative with redshift (Fig.~\ref{fig:dyn}), which suppresses the matter power spectrum relative to $\Lambda$CDM. But extrapolated beyond $z\simeq40$, the PL matter power spectrum instead turns over and grows relative to $\Lambda$CDM, the opposite of what its increasingly phantom-like $w(z)$ would suggest. Fixing $w_0$ and $w_a$ does not reproduce a physically sensible high redshift power spectrum for the unrestricted PL form, and doing so would require also adjusting the effective $w_a$. Thus, the high redshift PL predictions result from extrapolating the parametrization beyond its reliable range and should not be considered physically reliable.

We deal with this by freezing the PL equation of state at $z\simeq30$, before the problematic high redshift regime. 

The freezing is a phenomenological fix, not a physical prediction, and throughout this work PL is treated as an effective late time description of dark energy rather than one valid to arbitrarily high redshift.

\section{Observational Data and Methodology}
\label{sec:data}

\begin{table}[ht]
\centering
\caption{Uniform priors adopted for the sampled cosmological and dark energy parameters.}
\label{priors}
\begin{tabular}{lc}
\hline
Parameter & Prior Range \\
\hline
$\log(10^{10}A_s)$ & $[1.61,3.91]$ \\
$n_s$ & $[0.8,1.2]$ \\
$H_0$ & $[50,90]$ \\
$\omega_b \equiv\Omega_b h^2$ & $[0.005,0.1]$ \\
$\omega_{cdm}\equiv\Omega_{\rm c} h^2$ & $[0.001,0.99]$ \\
\hline
$w_0$ & $[-2,0.]$ \\
$w_a$ & $[-2.,1.0]$ \\
\hline
$\alpha${(PL)} & $[0,1]$ \\
\hline
$\alpha$ {(MPL)}&  $[0,5]$ \\
\hline
\end{tabular}
\end{table}

To constrain the cosmological parameters, including $\sum m_\nu$, we perform a joint analysis of CMB, BAO, and SNe Ia data. The background expansion and the perturbation evolution are computed with the Boltzmann solver CLASS~\cite{2011JCAP...07..034B}, interfaced with the Bayesian inference framework Cobaya~\cite{Torrado:2020dgo}. We set $N_{\rm ur}=0.00641$, which represents the additional ultrarelativistic contribution to the radiation density, while $N_{\rm ncdm}=1$ specifies one distinct non cold dark matter distribution in CLASS. Setting $\mathrm{deg}_{\rm ncdm}=3$ assigns a degeneracy of three to this distribution, corresponding to three degenerate massive neutrino species. Table~\ref{priors} lists the priors on the cosmological and dark energy parameters. For the PL model, large positive values of $\alpha$ lead to rapidly evolving high redshift behaviour; therefore, the prior range is chosen to avoid pathological features while allowing the parameter freedom relevant to the observations. We use the official Cobaya likelihood implementations for all datasets; the individual CMB, BAO, and SNe Ia likelihoods are described below.

Posteriors are sampled with the nested sampling algorithm PolyChord~\cite{Handley:2015fda}, which explores the parameter space efficiently and evaluates the Bayesian evidence at the same time. The bestfit parameters come from the maximum likelihood, with minimum chi-square
\begin{equation}
\chi^2_{\rm min}=-2\ln\mathcal{L}_{\rm max},
\end{equation}
where $\mathcal{L}_{\rm max}$ is the maximum likelihood. PolyChord also computes the Bayesian evidence directly,
\begin{equation}
\mathcal{Z}=\int \mathcal{L}(\boldsymbol{\theta})\,\pi(\boldsymbol{\theta})\,d\boldsymbol{\theta},
\end{equation}
where $\mathcal{L}(\boldsymbol{\theta})$ is the likelihood and $\pi(\boldsymbol{\theta})$ the prior over the model parameters. We use $\ln\mathcal{Z}$ for model comparison. The difference $\Delta\ln\mathcal{Z}$ between two models measures their relative preference. It weighs both the fit and the parameter volume each model uses to achieve it.

\subsection{Cosmic Microwave Background}

We use Planck 2018 CMB temperature, polarization, and lensing data through the official Planck PR4 likelihoods in Cobaya. High-multipole ($\ell>30$) $TT$, $TE$, and $EE$ spectra come from the PR4 CamSpec likelihood; low-multipole temperature ($2\leq\ell\leq30$) and $EE$ data come from Commander and SimAll, respectively~\cite{Planck:2018vyg}. We also include the Planck PR4 NPIPE lensing likelihood, from the CMB map four-point function~\cite{Carron:2022eyg}. We refer to this combination as CMB throughout.

\subsection{Baryon Acoustic Oscillations}

We use BAO measurements from DESI Data Release 2 (DR2)~\cite{DESI:2025zgx}, which combines bright galaxies (BGS), luminous red galaxies (LRGs), emission line galaxies (ELGs), quasars, and the Ly$\alpha$ forest to cover a broad redshift range. The likelihood constrains the transverse comoving distance $D_{\rm M}(z)$, the angle-averaged distance $D_{\rm V}(z)$, and the Hubble distance $D_{\rm H}(z)=c/H(z)$, all in units of the comoving sound horizon at the drag epoch, $r_{\rm d}$. We use the DESI DR2 measurements of $D_{\rm M}(z)/r_{\rm d}$, $D_{\rm V}(z)/r_{\rm d}$, and $D_{\rm H}(z)/r_{\rm d}$~\cite{DESI:2025zgx}.

\subsection{Type Ia Supernovae}
We use three independent SNe Ia compilations to constrain the late time expansion history. Pantheon+ has 1550 spectroscopically confirmed SNe Ia over $0.001<z<2.26$~\cite{Scolnic:2021amr,Brout_2022}. Union3 has 2087 cosmologically useful SNe Ia, provided as 22 binned distance moduli~\cite{Rubin:2023ovl}. DESY5~\cite{DES:2024tys} has 1635 SNe Ia over $0.10<z<1.13$ plus a low redshift sample of 194 supernovae over $0.025<z<0.10$, for 1829 objects in total.

\FloatBarrier

\setlength{\LTleft}{0pt}
\setlength{\LTright}{0pt}

\begin{longtable}{@{}p{0.07\linewidth}cccc@{}}
\caption{Best-fit values and $1\sigma$ ($68\%$ C.L.) uncertainties for the $\Lambda$CDM, CPL, PL, and MPL models obtained from the combined Planck + DESI DR2 BAO + Pantheon+, DESY5, and Union3 datasets. Upper limits are quoted at $95\%$ C.L. We also report the minimum $\chi^2$, $\Delta\chi^2_{\rm min}$, and Bayesian evidence for model comparison.}
\label{tab:constraints_combined}\\
\hline\hline
\multicolumn{5}{c}{\textbf{Planck + DESI DR2 BAO + Pantheon+}}\\
\hline
Parameter & $\Lambda$CDM & CPL & PL & MPL\\
\hline
\endfirsthead

\multicolumn{5}{c}%
{\textbf{Table~\ref{tab:constraints_combined} }}\\
\hline\hline
Parameter & $\Lambda$CDM & CPL & PL & MPL\\
\hline
\endhead

\hline
\multicolumn{5}{r}{\textit{Continued on next page}}\\
\endfoot

\hline\hline
\endlastfoot


$100\,\omega_{\rm b}$ &
$2.235\pm0.017$ &
$2.231\pm0.018$ &
$2.224\pm0.017$ &
$2.226\pm0.016$ \\

$\omega_{\rm cdm}$ &
$0.11746^{+0.00099}_{-0.00087}$ &
$0.1181\pm0.0013$ &
$0.1189^{+0.0011}_{-0.00095}$ &
$0.1186\pm0.0011$ \\

$100\,\theta_s$ &
$1.04191\pm0.00033$ &
$1.04185\pm0.00032$ &
$1.0418\pm0.00031$ &
$1.0418\pm0.00029$ \\

$\ln(10^{10}A_s)$ &
$3.077\pm0.03$ &
$3.07^{+0.035}_{-0.030}$ &
$3.038^{+0.016}_{-0.02}$ &
$3.065^{+0.031}_{-0.03}$ \\

$n_s$ &
$0.9685\pm0.0045$ &
$0.9668\pm0.0048$ &
$0.9654^{+0.0042}_{-0.0047}$ &
$0.9658\pm0.0043$ \\

$\tau_{\rm reio}$ &
$0.05^{+0.0091}_{-0.011}$ &
$0.050\pm0.011$ &
$0.0537^{+0.0081}_{-0.01}$ &
$0.051\pm0.010$ \\

$w_0$ &
$\dots$ &
$-0.85^{+0.060}_{-0.074}$ &
$-0.878^{+0.051}_{-0.043}$ &
$-0.845^{+0.044}_{-0.076}$ \\

$w_a$ &
$\dots$ &
$-0.54^{+0.33}_{-0.23}$ &
$-0.32\pm0.1$ &
$-0.51^{+0.2}_{-0.19}$ \\

$\alpha$ &
$\dots$ &
$\dots$ &
$0.37^{+0.15}_{-0.13}$ &
$1.23^{+0.22}_{-0.90}$ \\

$\sum m_\nu$ &
$<0.061$ &
$<0.09$ &
$<0.071$ &
$<0.095$ \\

\hline

$H_0$ &
$68.31^{+0.44}_{-0.36}$ &
$67.47\pm0.77$ &
$67.3^{+1.0}_{-0.68}$ &
$67.4\pm0.7$ \\

$\sigma_8$ &
$0.817^{+0.013}_{-0.010}$ &
$0.81^{+0.015}_{-0.011}$ &
$0.805^{+0.017}_{-0.01}$ &
$0.81^{+0.013}_{-0.010}$ \\

\hline

$\chi^2_{\rm min}$ &
$12390.909$ &
$12384.750$ &
$12384.970$ &
$12384.375$ \\

$\Delta\chi^2_{\rm min}$ &
$0$ &
$-6.159$ &
$-5.939$ &
$-6.54$ \\

$\ln\mathcal{Z}$  &
$-6244.4$ &
$-6247.15$ &
$-6247.06$ &
$-6247.2$ \\

$\Delta\ln\mathcal{Z}$ &
$0$ &
$-2.75$ &
$-2.66$ &
$-2.80$ \\

\hline\hline


\multicolumn{5}{c}{\textbf{Planck + DESI DR2 BAO + DESY5}}\\
\hline
Parameter & $\Lambda$CDM & CPL & PL & MPL\\
\hline

$100\,\omega_{\rm b}$ &
$2.235\pm0.017$ &
$2.229\pm0.02$ &
$2.225^{+0.014}_{-0.018}$ &
$2.227^{+0.015}_{-0.016}$ \\

$\omega_{\rm cdm}$ &
$0.1176\pm0.001$ &
$0.1183\pm0.0014$ &
$0.1189^{+0.0011}_{-0.00094}$ &
$0.1185\pm0.0011$ \\

$100\,\theta_s$ &
$1.0419^{+0.00027}_{-0.00031}$ &
$1.04184\pm0.00037$ &
$1.0418\pm0.00032$ &
$1.04182\pm0.00029$ \\

$\ln(10^{10}A_s)$ &
$3.079\pm0.031$ &
$3.067^{+0.039}_{-0.033}$ &
$3.039^{+0.016}_{-0.021}$ &
$3.064^{+0.034}_{-0.031}$ \\

$n_s$ &
$0.9682\pm0.0045$ &
$0.9666\pm0.0055$ &
$0.9656^{+0.0038}_{-0.0052}$ &
$0.9657\pm0.0045$ \\

$\tau_{\rm reio}$ &
$0.051\pm0.012$ &
$0.05\pm0.013$ &
$0.0537^{+0.0079}_{-0.01}$ &
$0.049\pm0.010$ \\

$w_0$ &
$\dots$ &
$-0.768\pm0.079$ &
$-0.83^{+0.045}_{-0.036}$ &
$-0.739^{+0.091}_{-0.080}$ \\

$w_a$ &
$\dots$ &
$-0.80^{+0.34}_{-0.30}$ &
$-0.37^{+0.2}_{-0.15}$ &
$-0.82^{+0.32}_{-0.26}$ \\

$\alpha$ &
$\dots$ &
$\dots$ &
$0.452^{+0.15}_{-0.077}$ &
$2.24^{+2.3}_{-1.7}$ \\

$\sum m_\nu$ &
$<0.067$ &
$<0.095$ &
$<0.068$ &
$<0.091$ \\

\hline

$H_0$ &
$68.20^{+0.45}_{-0.36}$ &
$66.69\pm0.9$ &
$66.3^{+1.2}_{-0.65}$ &
$66.61^{+0.71}_{-0.63}$ \\

$\sigma_8$ &
$0.817^{+0.014}_{-0.0097}$ &
$0.801^{+0.017}_{-0.014}$ &
$0.798^{+0.016}_{-0.011}$ &
$0.803^{+0.014}_{-0.011}$ \\

\hline

$\chi^2_{\rm min}$ &
$12634.2$ &
$12618.494$ &
$12618.48$ &
$12619.331$ \\

$\Delta\chi^2_{\rm min}$ &
$0$ &
$-15.706$ &
$-15.720$ &
$-14.869$ \\

$\ln\mathcal{Z}$ &
$-6364.95$ &
$-6364.38$ &
$-6364.55$ &
$-6364.57$ \\

$\Delta\ln\mathcal{Z}$ &
$0$ &
$0.57$ &
$0.40$ &
$0.38$ \\

\hline\hline


\multicolumn{5}{c}{\textbf{Planck + DESI DR2 BAO + Union3}}\\
\hline
Parameter & $\Lambda$CDM & CPL & PL & MPL\\
\hline

$100\,\omega_{\rm b}$ &
$2.236\pm0.017$ &
$2.23\pm0.018$ &
$2.224^{+0.014}_{-0.018}$ &
$2.23^{+0.016}_{-0.018}$ \\

$\omega_{\rm cdm}$ &
$0.11742^{+0.00099}_{-0.00082}$ &
$0.1183\pm0.0013$ &
$0.1189^{+0.0011}_{-0.00084}$ &
$0.1183\pm0.0014$ \\

$100\,\theta_s$ &
$1.04191\pm0.00032$ &
$1.04184\pm0.00033$ &
$1.04179\pm0.00031$ &
$1.04184\pm0.00037$ \\

$\ln(10^{10}A_s)$ &
$3.079^{+0.030}_{-0.025}$ &
$3.067^{+0.038}_{-0.032}$ &
$3.038^{+0.015}_{-0.020}$ &
$3.067\pm0.036$ \\

$n_s$ &
$0.9686\pm0.0045$ &
$0.9664\pm0.0049$ &
$0.9658^{+0.0038}_{-0.0049}$ &
$0.9666^{+0.0044}_{-0.0050}$ \\

$\tau_{\rm reio}$ &
$0.051\pm0.011$ &
$0.0506^{+0.013}_{-0.011}$ &
$0.0535^{+0.0074}_{-0.010}$ &
$0.0508^{+0.0095}_{-0.012}$ \\

$w_0$ &
$\dots$ &
$-0.716^{+0.11}_{-0.086}$ &
$-0.812^{+0.069}_{-0.045}$ &
$-0.708^{+0.098}_{-0.058}$ \\

$w_a$ &
$\dots$ &
$-0.92^{+0.26}_{-0.40}$ &
$-0.396^{+0.14}_{-0.08}$ &
$-0.91^{+0.28}_{-0.35}$ \\

$\alpha$ &
$\dots$ &
$\dots$ &
$0.488^{+0.17}_{-0.063}$ &
$2.6^{+1.0}_{-1.4}$ \\

$\sum m_\nu$ &
$<0.062$ &
$<0.096$ &
$<0.068$ &
$<0.088$ \\

\hline

$H_0$ &
$68.33^{+0.45}_{-0.34}$ &
$66.17^{+0.96}_{-1.1}$ &
$65.6^{+2.3}_{-1.1}$ &
$66.61^{+0.71}_{-0.63}$ \\

$\sigma_8$ &
$0.818^{+0.015}_{-0.009}$ &
$0.797\pm0.016$ &
$0.791^{+0.022}_{-0.015}$ &
$0.797^{+0.016}_{-0.013}$ \\

\hline

$\chi^2_{\rm min}$ &
$11011.49$ &
$11002.806$ &
$11001.296$ &
$11001.821$ \\

$\Delta\chi^2_{\rm min}$ &
$0$ &
$-8.684$ &
$-10.194$ &
$-9.669$ \\

$\ln\mathcal{Z}$ &
$-5554.046$ &
$-5554.59$ &
$-5555.74$ &
$-5554.73$ \\

$\Delta\ln\mathcal{Z}$ &
$0$ &
$-0.544$ &
$-1.694$ &
$-0.684$ \\

\hline

\end{longtable}

\section{Results}
\label{sec:res}
We present the constraints on the standard cosmological parameters, the dark energy equation of state, and $\sum m_\nu$ from the joint analysis of Planck 2018 CMB, DESI DR2 BAO, and each SNe Ia compilation, starting with Pantheon+ and then comparing to DESY5 and Union3.

\subsection{Planck + DESI DR2 BAO + Pantheon+}
\label{sec:res1}
Table~\ref{tab:constraints_combined} (upper panel) gives the constraints from Planck 2018 CMB, DESI DR2 BAO, and Pantheon+, comparing $\Lambda$CDM with CPL, PL, and MPL. As discussed in Sec.~\ref{sec:model_dde}, the PL equation of state is frozen at $z\simeq30$ to avoid its unphysical high redshift behaviour.

\begin{figure*}[t]
\centering
\includegraphics[scale=0.21]{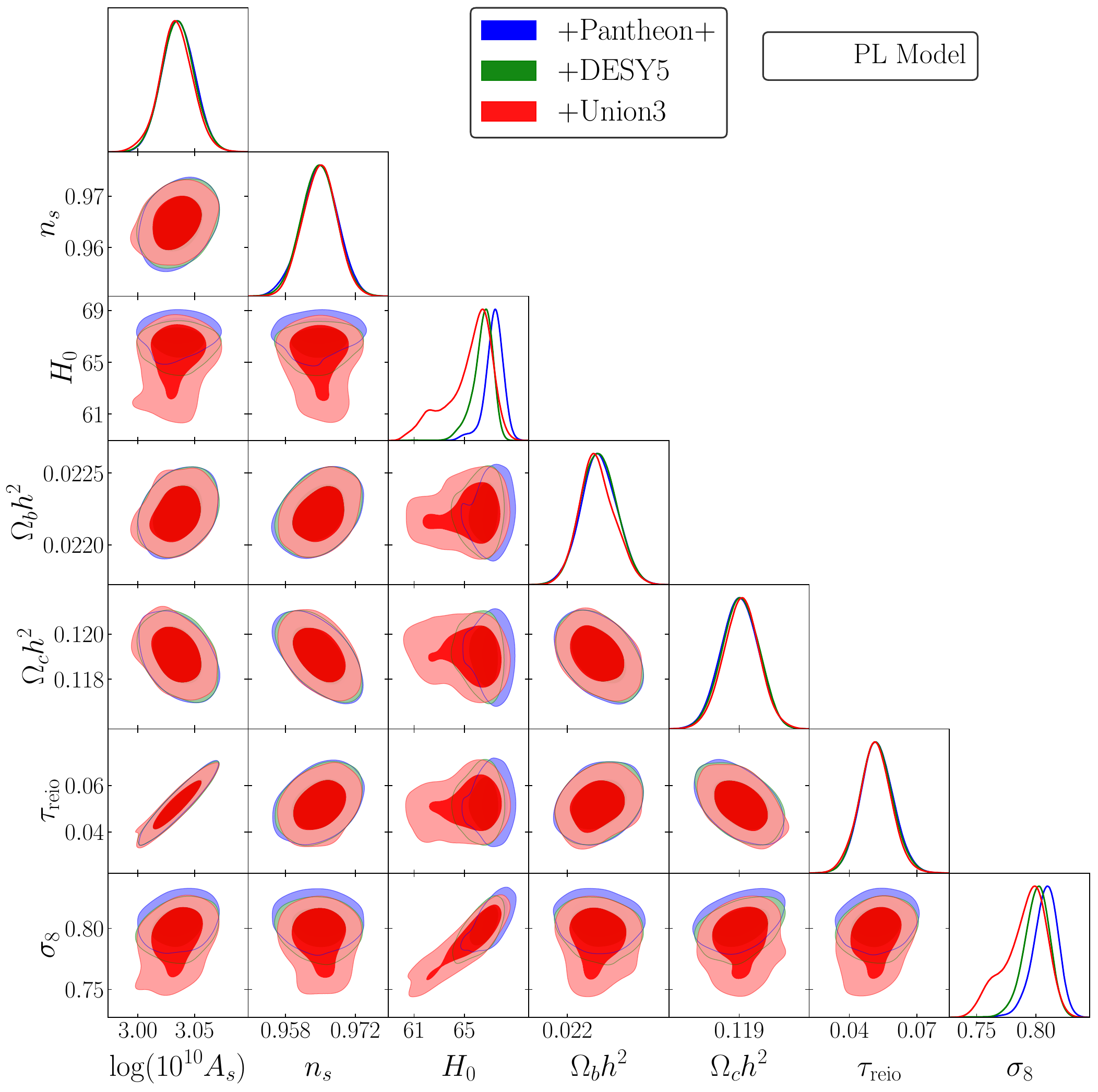}
\includegraphics[scale=0.21]{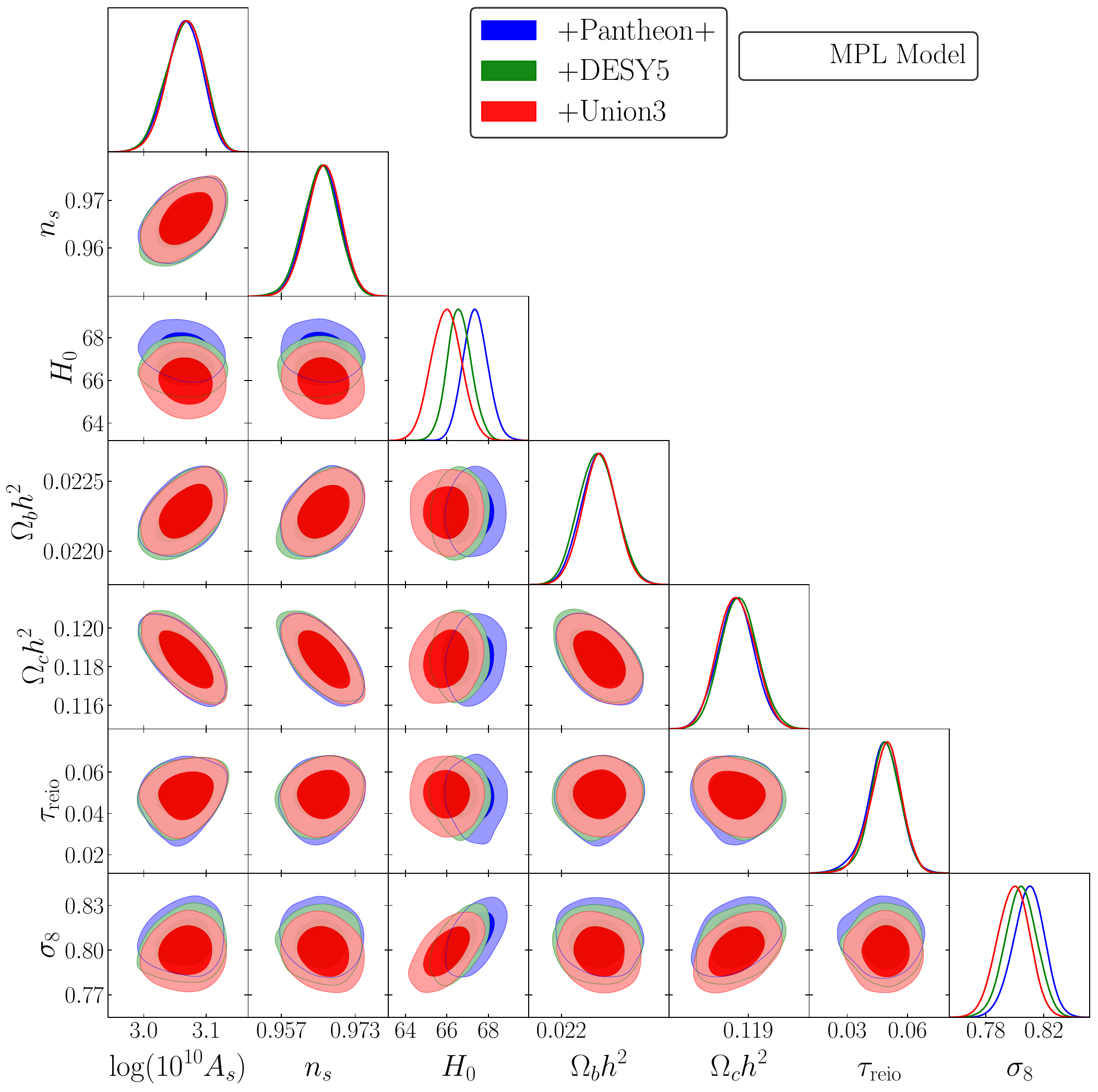}
\caption{Marginalized 2D posterior distributions for the cosmological parameters $\log(10^{10}A_s)$, $n_s$, $H_0$, $\Omega_b h^2$, $\Omega_c h^2$, $\tau_{\rm reio}$, and $\sigma_8$ for the PL (left) and MPL (right) dark energy parametrizations. The constraints are obtained from the joint analysis of Planck 2018 CMB and DESI DR2 BAO data combined with the Pantheon+, DESY5, and Union3 Type Ia supernova compilations. The contours correspond to the $68\%$ and $95\%$ confidence regions.}
\label{fig:results}
\end{figure*}

Figure~\ref{fig:results} shows the marginalized posteriors of the standard cosmological parameters. The baryon density, cold dark matter density, spectral index, amplitude, optical depth, and the derived $H_0$ and $\sigma_8$ stay essentially the same across the dark energy models. They overlap closely with $\Lambda$CDM. So the dynamical extensions mainly affect the late time expansion history. They leave the early-Universe sector, which the CMB constrains tightly, unchanged.

\begin{figure*}[t]
\centering
\includegraphics[scale=0.28]{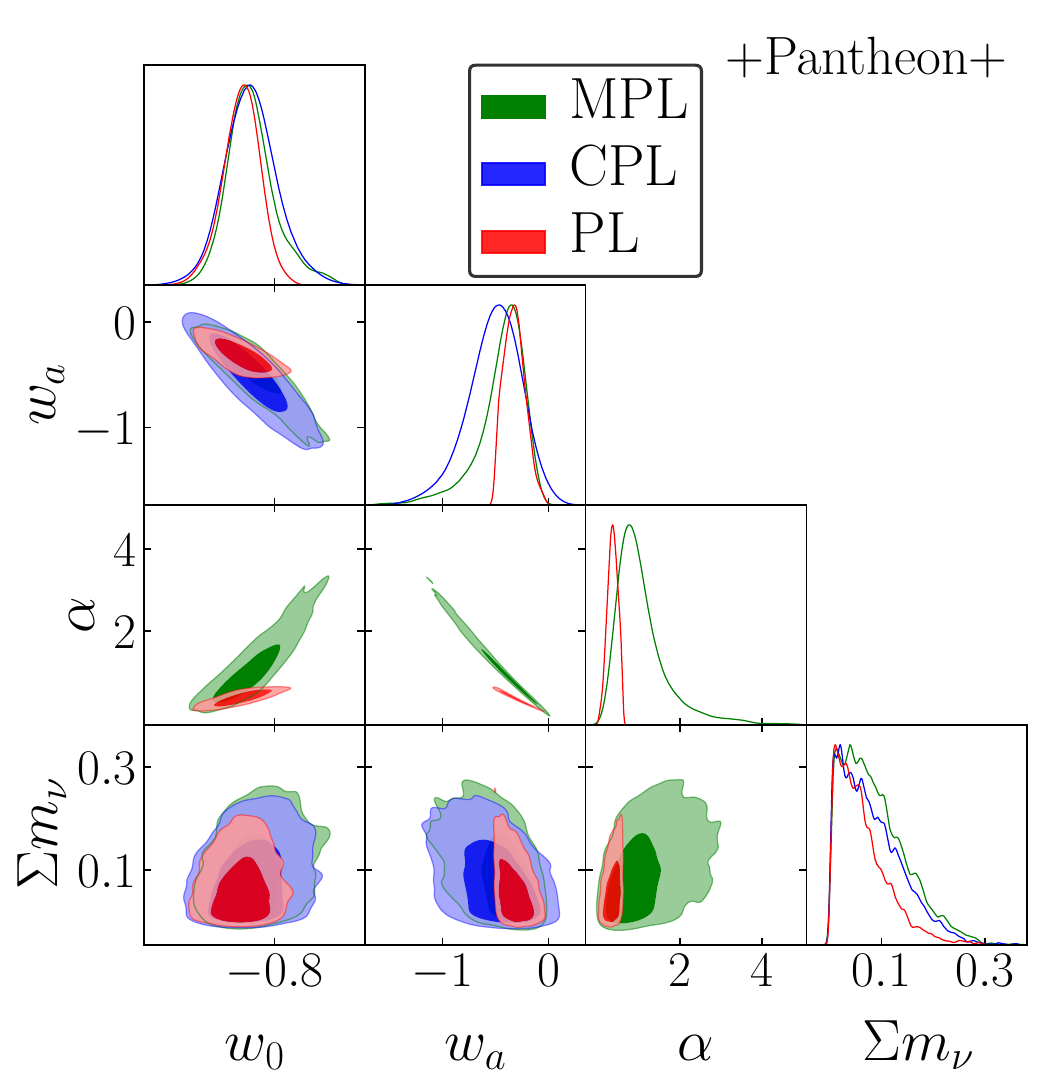}
\includegraphics[scale=0.28]{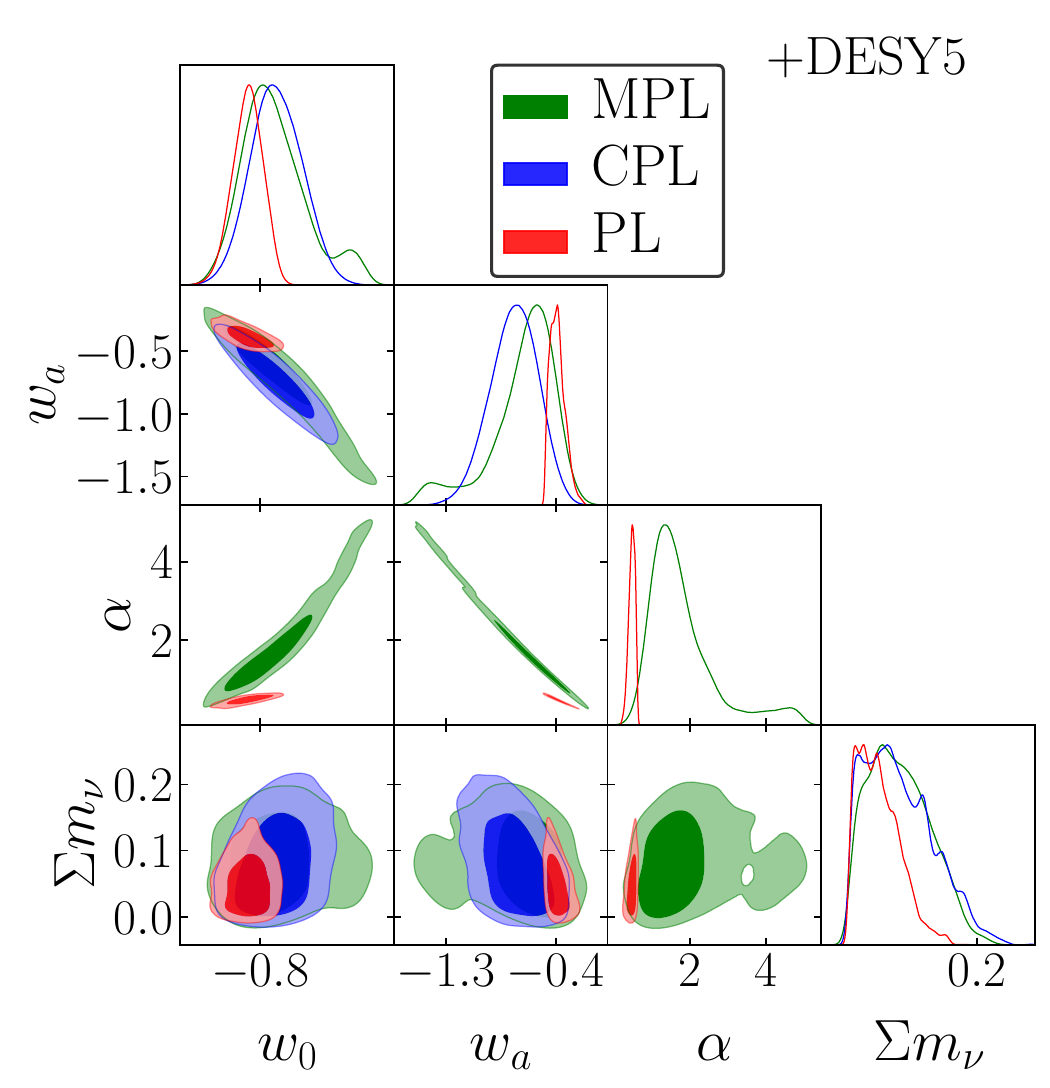}
\includegraphics[scale=0.28]{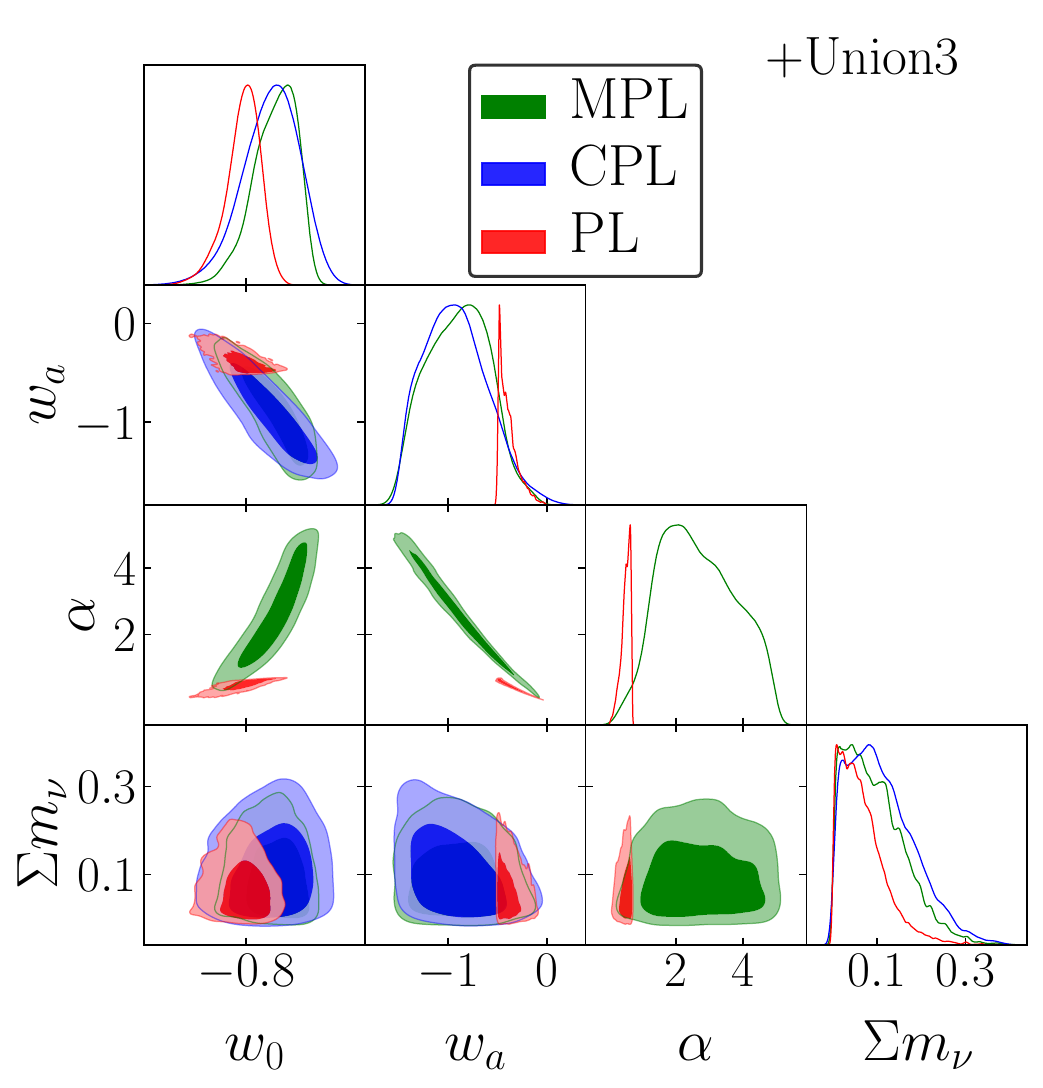}
\caption{Marginalized 2D posterior distributions for the dark energy parameters $w_0$, $w_a$, $\alpha$, and the total neutrino mass $\sum m_\nu$ for the MPL, CPL, and PL dark energy parametrizations. The constraints are obtained from the joint analysis of Planck 2018 CMB and DESI DR2 BAO data combined with the Pantheon+ (left), DESY5 (middle), and Union3 (right) Type Ia supernova compilations. The contours correspond to the $68\%$ and $95\%$ confidence regions.}
\label{fig:results2}
\end{figure*}

\begin{figure*}[t]
\centering
\includegraphics[scale=0.22]{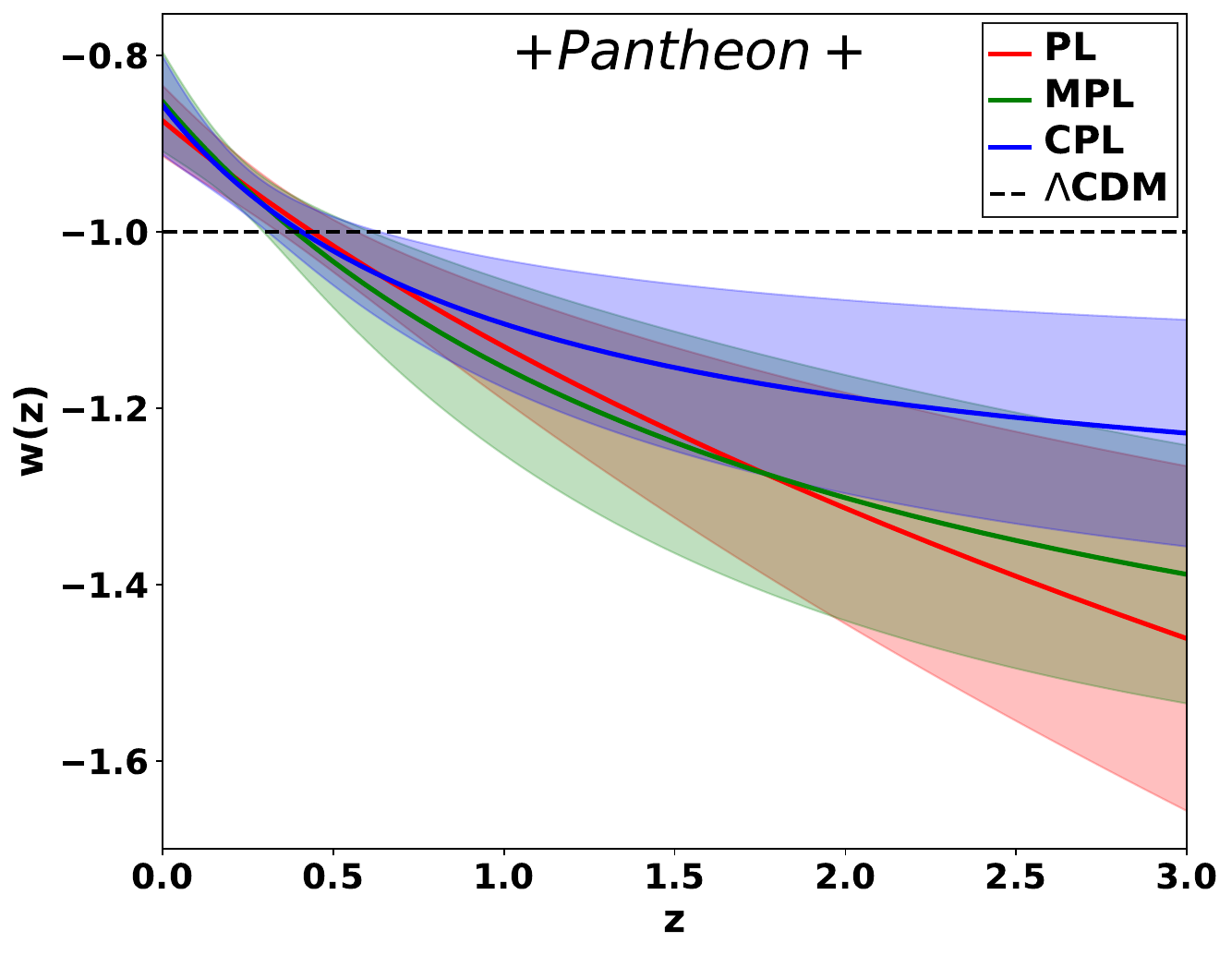}
\includegraphics[scale=0.22]{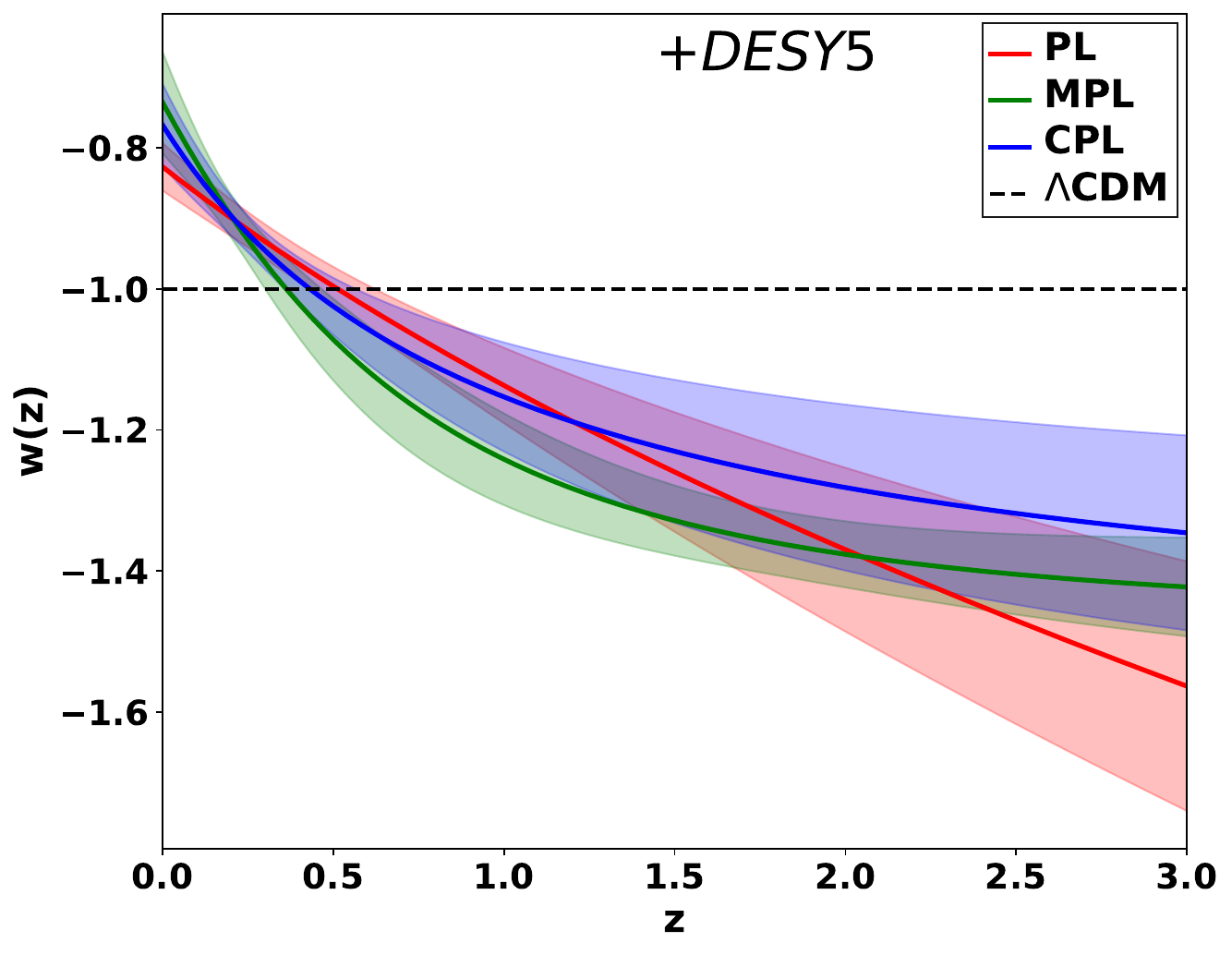}
\includegraphics[scale=0.22]{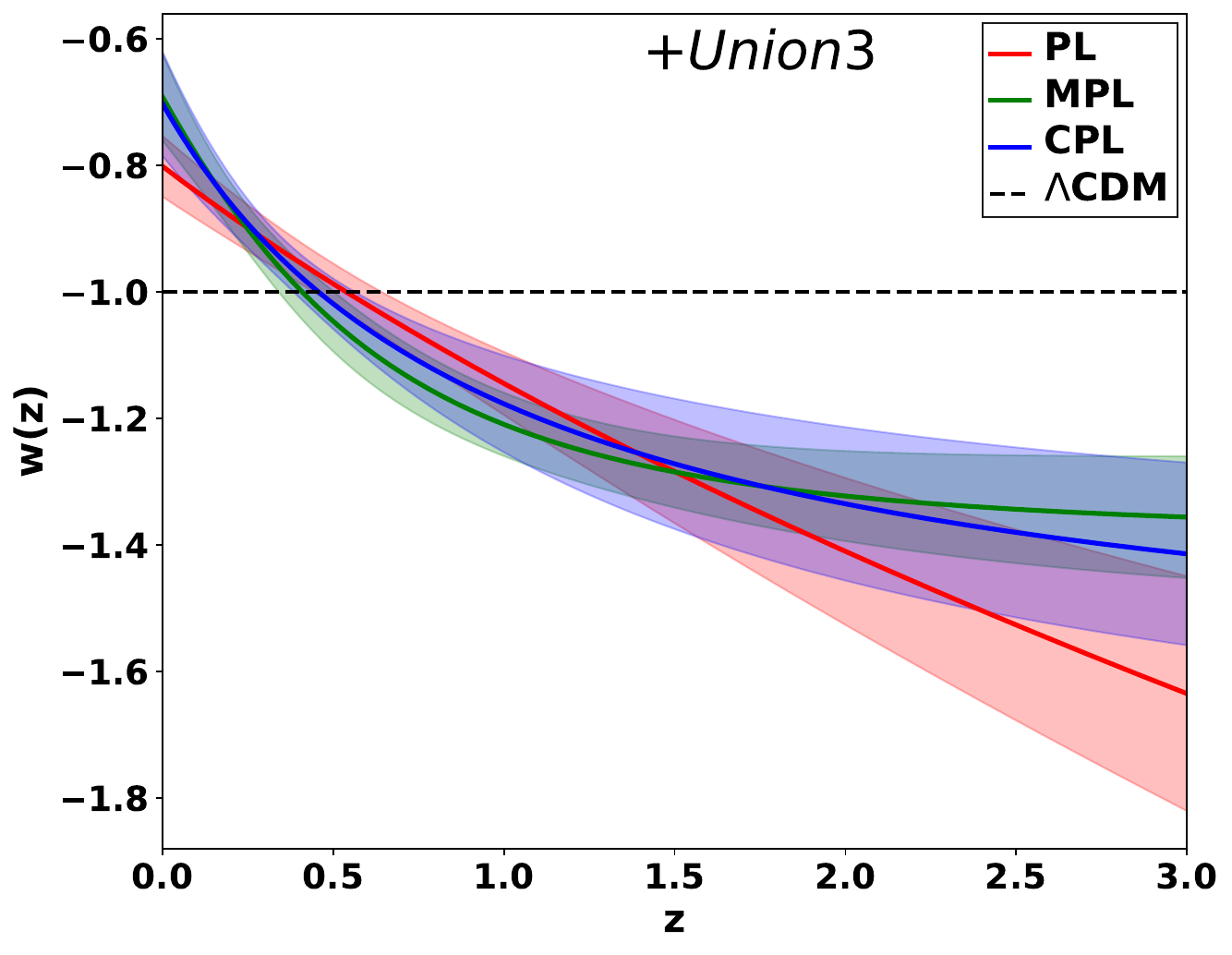}
\caption{Reconstructed evolution of the dark energy equation of state, $w(z)$, for the PL, MPL, and CPL parametrizations obtained from the joint analysis of Planck 2018 CMB and DESI DR2 BAO data combined with the Pantheon+ (left), DESY5 (middle), and Union3 (right) Type Ia supernova compilations. The solid curves represent the mean reconstructed equation of state, while the shaded regions denote the corresponding $1\sigma$ confidence intervals. The horizontal dashed line indicates the $\Lambda$CDM prediction, $w=-1$.}
\label{fig:results3}
\end{figure*}

Figure~\ref{fig:results2} shows the constraints on the dark energy parameters and $\sum m_\nu$, with bestfit values listed in Table~\ref{tab:constraints_combined}. All three models prefer a present day equation of state above $-1$, though their subsequent evolution differs. The reconstructed $w(z)$ (Fig.~\ref{fig:results3}) shows this directly. PL stays closest to $w=-1$ near the present epoch, while all three diverge substantially away from it. This shows how sensitive the reconstructed history is to the assumed functional form.

For the neutrino mass, $\Lambda$CDM gives the tightest bound, $\sum m_\nu<0.061~\mathrm{eV}$. Letting the dark energy equation of state vary relaxes this to $\sum m_\nu<0.090~\mathrm{eV}$ for CPL and $<0.095~\mathrm{eV}$ for MPL. PL gives a much tighter $\sum m_\nu<0.071~\mathrm{eV}$, close to $\Lambda$CDM. So the neutrino mass bound is sensitive to the functional form of $w(z)$ and its degeneracy with the late time expansion history.

We also compare the models through the minimum $\chi^2$ and the Bayesian evidence. Relative to $\Lambda$CDM, $\Delta\chi^2=-6.159$, $-5.939$, and $-6.54$ for CPL, PL, and MPL. MPL gives the largest improvement in fit. The evidence tells a different story. $\Delta\ln\mathcal{Z}(\ln\mathcal{Z}_{Model}-\ln\mathcal{Z}_{\Lambda CDM})$=$-2.75$, $-2.66$, and $-2.80$ for the same three models. PL is the least disfavoured, but $\Lambda$CDM is still preferred over all of them. This preference for $\Lambda$CDM over CPL agrees with the evidence analysis of Ref.~\cite{Ong:2026tta} for the same Planck+DESI DR2 BAO+Pantheon+ combination. So goodness of fit and Bayesian evidence can rank the dynamical models differently.

\subsection{Comparison with DESY5 and Union3}
\label{sec:res2}

The lower panels of Table~\ref{tab:constraints_combined} give the constraints from Planck 2018 CMB and DESI DR2 BAO combined with DESY5 and with Union3. The corresponding posteriors are in Figs.~\ref{fig:results} and~\ref{fig:results2}.

As with Pantheon+, the standard parameters stay consistent across all three supernova compilations. So the choice of SNe Ia sample barely affects the standard cosmological sector. The dark energy parameters are more sensitive to it. CPL and MPL both prefer $w_0>-1$ by a similar margin in both compilations, while PL settles on a somewhat more negative $w_0$. Bestfit values are given in Table~\ref{tab:constraints_combined}, and the reconstructed $w(z)$ is shown in Fig.~\ref{fig:results3}.

The neutrino mass bounds follow a consistent pattern. With DESY5, we get $\sum m_\nu<0.067$, $0.095$, $0.068$, and $0.091~\mathrm{eV}$ for $\Lambda$CDM, CPL, PL, and MPL. With Union3, the limits are $<0.062$, $0.096$, $0.068$, and $0.088~\mathrm{eV}$. PL again gives the tightest bound among the dynamical models in both cases. Unlike Pantheon+, where MPL is weakest, here CPL gives the weakest bound. These results demonstrate that the neutrino mass constraints depend not only on the observational data but also on the functional form adopted for dark energy. Allowing the equation of state to evolve beyond the cosmological constant introduces additional freedom in the expansion history, which can alter its degeneracy with $\sum m_\nu$ and consequently relax the upper bound. However, this effect is not uniform across parametrizations: PL yields neutrino mass constraints close to $\Lambda$CDM, whereas CPL and MPL permit larger neutrino masses. The same qualitative behaviour persists when Pantheon+ is replaced by DESY5 or Union3, although the relative bounds from CPL and MPL change. Thus, our comparison shows that a more flexible dark energy description does not necessarily lead to weaker neutrino mass constraints; the resulting bound depends on the specific form of the parametrization.

The statistical comparison also depends on the supernova compilation. For DESY5, we obtain $\Delta\chi^2_{\rm min}=-15.706$, $-15.720$, and $-14.869$ for CPL, PL, and MPL, respectively. The corresponding differences in Bayesian evidence are $\Delta\ln\mathcal{Z}=0.57$, $0.40$, and $0.38$, all of which indicate inconclusive evidence, despite a very small numerical preference for the dynamical dark energy models. For Union3, we find $\Delta\chi^2_{\rm min}=-8.684$, $-10.194$, and $-9.669$ for CPL, PL, and MPL, respectively, while the corresponding evidence differences are $\Delta\ln\mathcal{Z}=-0.544$, $-1.694$, and $-0.684$. These results indicate inconclusive evidence for CPL and MPL, whereas the PL model shows weak evidence in favour of $\Lambda$CDM. Despite the dependence of the Bayesian evidence on the supernova compilation, the main results remain consistent across all three datasets: PL yields the tightest neutrino mass constraint among the dynamical dark energy models, and all three dynamical models provide better minimum-$\chi^2$ fits than $\Lambda$CDM.

\section{Conclusions}
\label{sec:conclusion}

We have examined how the cosmological bound on the total neutrino mass depends on the assumed dark energy parametrization. Beyond $\Lambda$CDM, we tested CPL, PL, and MPL models. These models are constrained jointly by Planck 2018 CMB, DESI DR2 BAO, and three Type Ia supernova compilations (Pantheon+, DESY5, Union3), using PolyChord~\cite{Handley:2015fda} for parameter estimation, goodness of fit, and Bayesian evidence.

The standard cosmological parameters ($H_0$, $\Omega_bh^2$, $\Omega_ch^2$, $n_s$, $\tau_{\rm reio}$, $\sigma_8$) are essentially unaffected by the choice of dark energy model or supernova compilation. The dark energy parameters are not. All three dynamical models prefer $w_0>-1$ today, but their reconstructed histories diverge substantially away from the present epoch. A good fit to the standard parameters does not imply a unique dark energy history.

The neutrino mass bound depends on this choice. With Pantheon+, we find $\sum m_\nu<0.061$, $0.090$, $0.071$, and $0.095~\mathrm{eV}$ for $\Lambda$CDM, CPL, PL, and MPL. With DESY5, the limits are $<0.067$, $0.095$, $0.068$, and $0.091~\mathrm{eV}$, and with Union3, $<0.062$, $0.096$, $0.068$, and $0.088~\mathrm{eV}$. PL consistently gives the tightest bound among the dynamical models, staying close to $\Lambda$CDM in all three supernova compilations. CPL and MPL both allow more mass. Which of the two is weaker depends on the data. MPL gives the loosest bound with Pantheon+, and CPL does with DESY5 and Union3. So the neutrino mass limit is sensitive to both the assumed $w(z)$ and the supernova sample used.

Our results further demonstrate that allowing a more flexible dark energy equation of state does not necessarily lead to a uniformly weaker neutrino mass constraint. Although additional freedom in the expansion history can alter the degeneracy between dark energy and $\sum m_\nu$, the impact depends on the functional form of the parametrization. In particular, PL yields neutrino mass bounds close to $\Lambda$CDM, whereas CPL and MPL permit larger neutrino masses across the supernova compilations considered. This comparison highlights the importance of testing alternative dark energy parametrizations when interpreting cosmological neutrino mass limits, rather than attributing differences in the constraints solely to changes in the observational data.

The three dynamical dark energy models consistently provide better minimum-$\chi^2$ fits than $\Lambda$CDM; however, this improvement is not reflected uniformly in the Bayesian evidence. For DESY5, the evidence differences indicate inconclusive support, with a very small numerical preference for the dynamical models. In contrast, Union3 yields inconclusive evidence for CPL and MPL, but weak evidence in favour of $\Lambda$CDM for PL. For Pantheon+, the Bayesian evidence also favours $\Lambda$CDM despite the improved bestfit $\chi^2$ of the dynamical models, in agreement with the similar finding reported by Ong et al~\cite{Ong:2026tta}. These results highlight that the preference inferred from the bestfit goodness of fit can differ from that based on Bayesian evidence, and that this difference depends on the adopted supernova compilation.

These results demonstrate that cosmological neutrino mass constraints depend on the functional form adopted for the dark energy equation of state, even when comparing parametrizations with the same number of free parameters.  The tighter neutrino mass bound from PL, closer to $\Lambda$CDM than CPL or MPL, traces back to its distinct high redshift behaviour once late time freezing is imposed. Upcoming data from DESI, Euclid, the Vera C. Rubin Observatory, the Nancy Grace Roman Space Telescope, CMB-S4, and LiteBIRD should tighten these bounds and better separate genuine dark energy dynamics from parametrization artifacts.

\section*{Acknowledgments}

The authors acknowledge the High Performance Computing facility Pegasus at IUCAA, Pune, India, for providing the computational resources used in this work. S.A. acknowledges financial support from the Council of Scientific and Industrial Research (CSIR), Government of India, through the CSIR NET-SRF fellowship (File No.~09/0466(12904)/2021).

\bibliographystyle{JHEP} 
\bibliography{reference}

\end{document}